\ifdefined\pdfobjcompresslevel\pdfobjcompresslevel=0\fi
\documentclass[sigconf,natbib=true,nonacm]{acmart}

\usepackage{array,colortbl,multirow}
\usepackage{tikz}
\usetikzlibrary{arrows.meta}
\newcommand{\readreccheck}{%
  \tikz[baseline=-0.5ex,x=1ex,y=1ex]{%
    \draw[line width=0.6pt,line cap=round,line join=round]
      (0,0.4)--(0.3,0.1)--(0.95,0.95);}%
}

\definecolor{ReadRecHistory}{HTML}{1F4F7A}
\definecolor{ReadRecReadout}{HTML}{76518E}
\definecolor{ReadRecPrediction}{HTML}{A65C17}
\newcommand{\readrecterm}[3]{%
  \underbrace{\begingroup
    \setlength{\fboxsep}{1.6pt}%
    \colorbox{#1!10}{$\displaystyle #2$}%
  \endgroup}_{\text{\scriptsize\textcolor{#1}{#3}}}%
}

\setcopyright{none}
\begin{document}

\title[ReadRec]{Latent Readouts for LLM-Based Recommendation}
\author{Zesheng Li}
\affiliation{
  \department{School of Computer Science and Technology}
  \institution{University of Chinese Academy of Sciences}
  \country{China}
}
\email{lizesheng26@mails.ucas.ac.cn}

\author{Shan Chen}
\affiliation{
  \department{School of Computer Science and Technology}
  \institution{University of Chinese Academy of Sciences}
  \country{China}
}
\email{ChenShan\_17@163.com}

\author{Chengchang Pan}
\affiliation{
  \department{School of Computer Science and Technology}
  \institution{University of Chinese Academy of Sciences}
  \country{China}
}
\email{166353314@qq.com}

\author{Honggang Qi}
\affiliation{
  \department{School of Computer Science and Technology}
  \institution{University of Chinese Academy of Sciences}
  \country{China}
}
\email{hgqi@ucas.ac.cn}

\renewcommand{\shortauthors}{Li et al.}

\begin{abstract}
Language-model recommenders form latent states by feeding back hidden
states or generating preliminary recommendations. Can the title
decoder form these states as it reads the interaction history?
ReadRec appends learned readouts to the history prompt. Causal
attention lets each readout gather evidence from the history.
Next-title prediction trains the readouts and decoder jointly.
We derive how the readouts depend on historical tokens and how
title supervision updates their queries. On three product domains,
ReadRec improves all four metrics over the corresponding decoder
baseline under both decoding settings. It leads IntuRec in 11 of
12 comparisons under B decoding and all 12 under D. Four readouts
add 6,144 parameters to a 1.5B decoder. ReadRec reaches 2.65--2.68
times IntuRec's online throughput on an A800 and uses 50.2\% fewer
parameters in its online recommendation pipeline.
The code is available at \url{https://github.com/LIZESHENG13/ReadRec}.
\end{abstract}


\begin{teaserfigure}
  \centering
  \includegraphics[width=\textwidth]{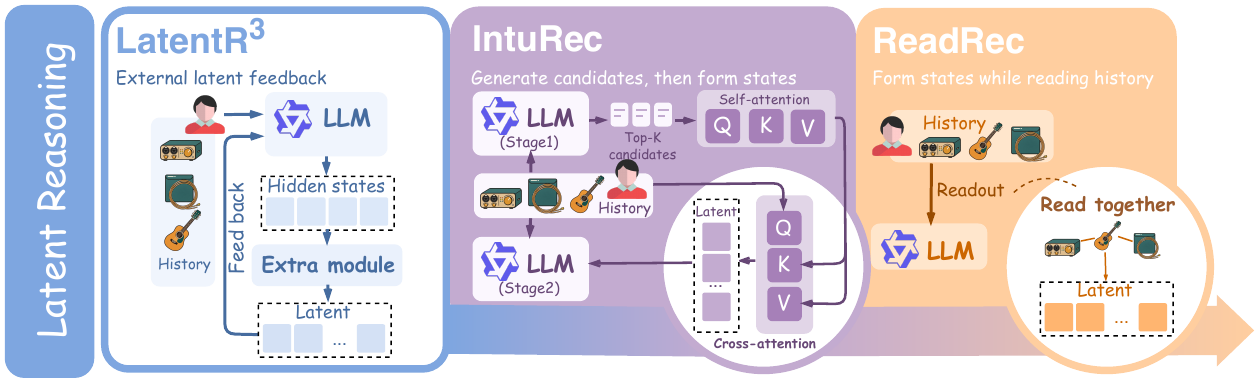}
  \caption{Three ways to form latent states for recommendation.}
  \Description{Three panels show latent-state feedback in LatentR3,
    candidate-guided latent reasoning in IntuRec, and history tokens
    and readout positions processed together in ReadRec.}
  \label{fig:latent-reasoning-comparison}
\end{teaserfigure}

\maketitle

\setlength{\parfillskip}{0pt plus .46\columnwidth}
\setlength{\parskip}{2pt}

\section{Introduction}
\label{sec:introduction}

Sequential recommendation uses ordered interactions to predict what a
user will choose next. An LLM can read the history as a sequence of item
titles and generate a title grounded in the catalog~\citep{bao2025bigrec}.
Consider a user who bought a steel-string acoustic guitar, replacement
strings, and a USB audio interface. The guitar and strings suggest
picks. The guitar and interface point to a recording setup where a
microphone would be relevant. The same item supports different
predictions depending on which interaction it is paired with. The
decoder must connect the interactions and retain details such as
which accessories fit the user's instrument.

Latent reasoning introduces continuous states that can combine evidence
from the history before the recommender makes a prediction~\citep{tang2026rearec}.
Some LLM-based recommenders derive a latent vector from the decoder's
hidden states and feed it back as an input~\citep{zhang2026latentr3}.
Others first generate a recommendation list and use it together with
the history to guide latent reasoning~\citep{liu2026inturec}. Both
approaches construct latent inputs in a separate step before the
decoder generates the final titles.
The title decoder already processes the history before generating the
first title token, and its attention can combine evidence at later
input positions. Can the decoder \textbf{form useful latent states
while reading the history} and use them to rank the next items
within the same recommendation stage?

We present \textbf{ReadRec}, which appends learned \emph{latent readouts}
to the history. The decoder contextualizes them as it processes the
input and generates titles from both the readout states and the
original history (Figure~\ref{fig:latent-reasoning-comparison}).
In the guitar example, this gives the decoder positions where it can
combine evidence about strings or recording gear, while the original
titles remain available when it predicts a particular accessory.
We test whether the added positions improve the ranking while keeping
the work of generating recommendations close to that of a single decoder.
\begin{list}{\small\textbullet}{%
  \setlength{\leftmargin}{0.85em}%
  \setlength{\labelwidth}{0.4em}%
  \setlength{\labelsep}{0.45em}%
  \setlength{\itemindent}{0pt}%
  \setlength{\listparindent}{0pt}%
  \renewcommand{\makelabel}[1]{\makebox[\labelwidth][l]{#1}}%
  \setlength{\topsep}{2pt}%
  \setlength{\partopsep}{0pt}%
  \setlength{\itemsep}{2pt}%
  \setlength{\parsep}{0pt}}%
\setlength{\emergencystretch}{1em}
\item We introduce \textbf{latent readouts}, a configurable number of
  learned positions for representing evidence from the interaction history.
\item We use the same decoder to form readout states and generate titles
  in a \textbf{single recommendation stage}. Next-title prediction trains
  the readouts and the decoder jointly.
\item We show higher ranking quality across three product domains.
  ReadRec improves all four metrics under matched D decoding
  and reaches \textbf{2.65--2.68 times} IntuRec's online throughput
  with one decoder in the recommendation pipeline.
\end{list}

\section{Related Work}
\label{sec:related-work}

\begingroup
\setlength{\emergencystretch}{1em}
\setlength{\parindent}{2em}
\setlength{\parskip}{.5\baselineskip}
\noindent\hspace*{\parindent}\textbf{Sequential preference modeling.}
Recurrent and convolutional recommenders capture order and local patterns
in sequences of item interactions~\citep{hidasi2016gru4rec,tang2018caser}.
Transformer recommenders use causal attention to predict the next
item~\citep{kang2018sasrec} or bidirectional attention to recover masked
items~\citep{sun2019bert4rec}. RecFormer represents item attributes and interaction histories as text
and retrieves the next item by matching their
encodings~\citep{li2023recformer}. Titles give sequential models a
way to represent both an item's role in the interaction sequence and
its attributes, such as brand or product type.

\textbf{Language models for recommendation.}
Text-to-text recommendation uses prompts to express several tasks with a
shared language modeling objective~\citep{geng2022p5}. A language
model can rank a list of candidate items by examining their titles
and the user's interaction history~\citep{hou2024zeroshot}.
LLaRA adds collaborative information by projecting embeddings from a
sequential recommender into the LLM's input space~\citep{liao2024llara}.
The resulting prompt combines the meaning of the titles with
collaborative signals learned from many users' interactions.

\textbf{Catalog grounding and generative decoding.}
Generative retrieval can represent an item as a sequence of learned
semantic codewords~\citep{rajput2023tiger}. BIGRec generates item
descriptions and grounds them in the catalog~\citep{bao2025bigrec}.
For title generation, $D^3$ changes how length normalization treats
highly probable tokens and uses a text-free recommender to diversify
results~\citep{bao2024d3}. A decoding rule can change the ranking
even when the decoder weights stay fixed. Holding the rule constant
helps isolate how the model's use of history changes the ranking.

\textbf{Latent reasoning for recommendation.}
Continuous reasoning in LLMs can feed the last hidden state back as an
embedding for the next reasoning step~\citep{hao2025coconut}. Sequential
recommenders refine the final state or the states of the entire history,
and learned triggers can start parallel reasoning
trajectories~\citep{tang2026rearec,liu2025lares,tang2026plr}. Other approaches
factorize latent states to capture distinct preferences or extract
intents to condition a separate reasoner~\citep{gao2026flr,shao2025igrsr}.
LatentR$^3$ generates its latent vectors with an added attention layer
and trains the model with supervised fine-tuning followed by reinforcement
learning~\citep{zhang2026latentr3}. IntuRec initializes its latent state
using the history and a first-stage list of recommended
items~\citep{liu2026inturec}. In ReadRec, causal attention forms
these intermediate states during the decoder's pass over the history.

\textbf{Continuous prompts and history readouts.}
Prefix tuning learns attention prefixes for frozen language
models~\citep{li2021prefix}. Prompt tuning adapts a frozen model
through learned input embeddings~\citep{lester2021prompt}. PERSOMA
encodes individual interaction histories as personalized
prompts~\citep{hebert2024persoma}. Continuous states can also compress
context. Gist tokens restrict attention to distill prompts into reusable
states~\citep{mu2023gist}. In-context autoencoding learns memory slots
using reconstruction and language modeling~\citep{ge2024icae}. CARE
uses learned queries at successive semantic ID decoding steps and exposes
progressively more history to these queries~\citep{lin2026care}. ReadRec
also relates to pause tokens, which add positions for decoder
computation before answer generation~\citep{goyal2024pause}. ReadRec
learns its readouts jointly with the decoder, and generation can
attend to both the readouts and the original item titles.
\par
\endgroup

\section{Method}
\label{sec:method}

\begin{figure*}[t]
\centering
\includegraphics[width=.82\textwidth]{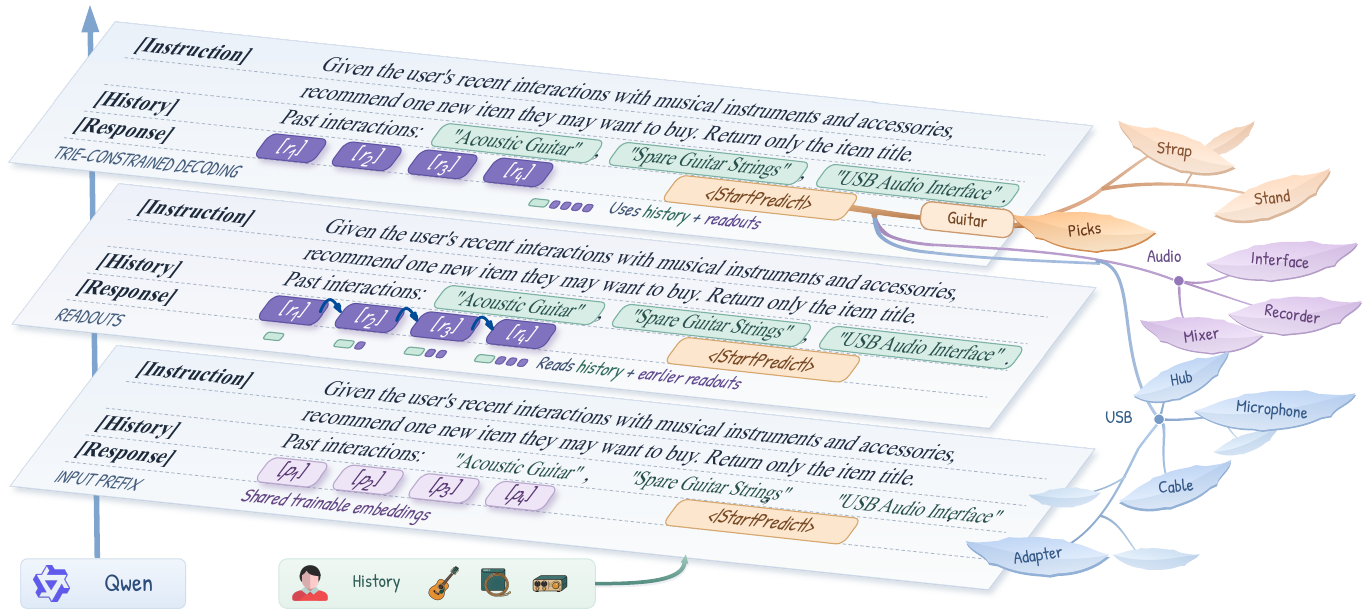}
\caption{ReadRec with four latent readouts and catalog-constrained title generation.}
\Description{Three levels show the ReadRec input prefix, contextualized
readouts, and trie-constrained title decoding. A history of an acoustic
guitar, spare strings, and a USB audio interface precedes four trainable
readout embeddings and a start token. Readout states gather historical
information, and title prediction accesses both the history and the
readouts. Example branches illustrate valid title prefixes in the catalog.}
\label{fig:readrec-overview}
\end{figure*}

ReadRec places trainable readout embeddings after the interaction
history. The causal decoder processes the history and readouts together
and uses both to predict the next item title (Figure~\ref{fig:readrec-overview}).

\subsection{Preliminary}
\label{sec:readrec-input}

\paragraph{\textbf{Next-item prediction.}}
Let $\mathcal I$ be the item catalog. Each example consists of an
ordered interaction history $H=(i_1,\ldots,i_n)$ and the user's next
item $i^+\in\mathcal I$. We formulate next-item prediction as title
generation~\citep{bao2025bigrec}. The text prompt $x(H)$ contains the
task instruction, the titles in interaction order, and the response
header. Write $x(H)=(x_1,\ldots,x_T)$ for its token sequence and let
$\mathcal H\subseteq\{1,\ldots,T\}$ index the historical title tokens.
For each $i\in\mathcal I$, $y(i)$ denotes its tokenized title followed
by an end-of-prediction token. The target is $y=y(i^+)=(y_1,\ldots,y_L)$.
Training uses the tokens of the observed title as prediction targets.
Inference compares completed titles from the catalog, with each
sequence score depending on the history and the probabilities of its
successive tokens.

\paragraph{\textbf{Latent reasoning.}}
Latent reasoning forms continuous states $R(H)$ from the interaction
history. The title decoder conditions on both sources when assigning
a probability to a candidate item title:
\begin{equation}
\pi(y\mid x(H),R(H)) =
\prod_{u=1}^{L}\pi(y_u\mid x(H),R(H),y_{<u}),
\label{eq:latent-title-likelihood}
\end{equation}
where $y_{<u}$ denotes the preceding title tokens.

\subsection{Latent Readouts}
\label{sec:readrec-attention}

\paragraph{\textbf{Input sequence.}}
ReadRec places $m$ readouts after the history. Their decoder states
form $R(H)$. Each readout position $r$ starts from
an independently trainable embedding $p_r$ of width $d$. The
$m$ embeddings $P=(p_1,\ldots,p_m)$ add $md$ trainable parameters
and are shared across users. The readout count $m$ is a model
hyperparameter, set to four in the main comparison. Let $E_\theta$
be the token embedding map and let $b$ mark the start of prediction.
The text embeddings, readouts, and start token form the input sequence:
\begin{equation}
X(H;P)=
\bigl(
\readrecterm{ReadRecHistory}{E_\theta(x(H))}{History prompt},
\readrecterm{ReadRecReadout}{p_1,\ldots,p_m}{Readout inputs},
\readrecterm{ReadRecPrediction}{E_\theta(b)}{Start token}
\bigr).
\label{eq:readrec-prefix}
\end{equation}
The $T$ embeddings $E_\theta(x(H))$ precede the readouts in the
causal prefix. Position $T+r$ can attend to the historical tokens
and earlier readouts, so the decoder builds $R(H)$ as it reads
the interaction history in the same forward pass.

\begingroup
\setlength{\fboxsep}{6pt}
\noindent\fcolorbox{ReadRecHistory!35}{ReadRecHistory!4}{%
  \begin{minipage}{\dimexpr\linewidth-2\fboxsep-2\fboxrule\relax}
    \small
    \textbf{ReadRec input prompt}\par\smallskip
    Below is an instruction that describes a task, paired with an input that
    provides further context. Write a response that appropriately completes
    the request.\par\smallskip
    \texttt{\#\#\# Instruction:}\par
    Given a list of \texttt{\{category\}} the user recetenly enjoy, please
    write a new \texttt{\{category\}} that the user may bought\par\smallskip
    \texttt{\#\#\# User Input:}\par
    The user has palyed the following \texttt{\{category\}s} before:
    \texttt{\{history titles\}}.\par\smallskip
    \texttt{\#\#\# Response:}\par
    \textcolor{ReadRecReadout}{\texttt{<|Thought|>}}%
    \textcolor{ReadRecReadout}{\texttt{<|Thought|>}}%
    \textcolor{ReadRecReadout}{\texttt{<|Thought|>}}%
    \textcolor{ReadRecReadout}{\texttt{<|Thought|>}}\par
    \textcolor{ReadRecPrediction}{\texttt{<|StartPredict|>}}
  \end{minipage}%
}
\par
\endgroup
\smallskip
\noindent We fill the braced fields with the domain and a list of
quoted titles separated by commas. The four markers stand for
$p_1,\ldots,p_4$ in order. Line wrapping is for display.

\paragraph{\textbf{Reading the history.}}
Consider one head in one decoder layer with full causal attention and
zero attention dropout. Let $\mathcal J_t$ be the valid positions at
or before position $t$, including $t$. Write
$q_t$, $k_j$, and $v_j$ for the query, key, and value after the head's
projections, with positional information included in the query and
key. For a head of width $d_h$, the attention logits, probabilities,
and output are
\begin{equation}
\begin{aligned}
\eta_{tj}&=\frac{q_t^\top k_j}{\sqrt{d_h}},\\
a_{tj}&=\frac{\exp(\eta_{tj})}{\sum_{k\in\mathcal J_t}\exp(\eta_{tk})},\\
c_t&=\sum_{j\in\mathcal J_t} a_{tj}v_j .
\end{aligned}
\label{eq:readrec-attention}
\end{equation}
The decoder combines the head outputs using its existing output
projection, residual connections, and feed-forward layers.

\begin{proposition}[History dependence]
\label{prop:readrec-history}
For a readout position $t=T+r$, assume the history is nonempty and
all unmasked logits are finite. Let $\rho_t=\sum_{j\in\mathcal H}a_{tj}$,
and let $c_{t,H}$ and $c_{t,O}$ be the attention-weighted means of the
values over $\mathcal H$ and $\mathcal J_t\setminus\mathcal H$,
respectively, with weights normalized on each set. Then
\begin{equation}
c_t=\rho_t c_{t,H}+(1-\rho_t)c_{t,O},\qquad 0<\rho_t<1 .
\label{eq:readrec-history-mixture}
\end{equation}
In the first layer, fix token positions and all input embeddings
except the embedding $z_j$ at a history position $j$. If the value
Jacobian $\mathrm D_{z_j}v_j$ has rank at least two, the head output
has a nonzero Jacobian with respect to $z_j$. This dependence also
holds for the readout's attention residual if the multi-head output
projection has full column rank.
\end{proposition}

\begin{proof}
The causal mask makes every historical position visible to the readout.
Each visible position has positive softmax mass, and the readout itself
lies outside $\mathcal H$. Splitting the sum in
Eq.~\eqref{eq:readrec-attention} by the two sets gives
Eq.~\eqref{eq:readrec-history-mixture}. In the first layer, varying $z_j$
changes only $k_j$ and $v_j$ in this attention row. The query comes from
the fixed readout embedding. Differentiating both the values and
their softmax weights gives the following Jacobian:
\begin{equation}
\mathrm D_{z_j}c_t
=a_{tj}\Bigl[
\underbrace{\mathrm D_{z_j}v_j}_{\text{\scriptsize Value change}}
+
\underbrace{(v_j-c_t)(\nabla_{z_j}\eta_{tj})^\top}
           _{\text{\scriptsize Attention reweighting}}
\Bigr].
\label{eq:readrec-history-jacobian}
\end{equation}
The outer product has rank at most one. Since $a_{tj}>0$,
\begin{equation}
\operatorname{rank}(\mathrm D_{z_j}c_t)
\geq \operatorname{rank}(\mathrm D_{z_j}v_j)-1 \geq 1.
\end{equation}
Let $C_t$ concatenate the head outputs. Its derivative contains
the nonzero head derivative. Full column rank of $W_O$ then
preserves this dependence in the residual $p_r+W_OC_t$.
\end{proof}

For a block with RMS normalization before attention, let $N(z)$
denote the normalization, $D_\gamma$ its diagonal scale matrix, and
$s^2=\|z\|^2/d+\epsilon$. Differentiating $N(z)=D_\gamma z/s$ gives
\begin{equation*}
\mathrm D_zN(z)=D_\gamma\left(\frac{I}{s}-\frac{zz^\top}{d s^3}\right).
\end{equation*}
The matrix in parentheses scales directions orthogonal to $z$ by $1/s$
and scales the direction of $z$ by $\epsilon/s^3$. Hence the Jacobian is
invertible for $\epsilon>0$ and nonzero scale coefficients. The value
projection $v_j=W_V N(z_j)+b_V$ then has a Jacobian of the same rank as
$W_V$.

For two visible history positions $j,k$, the shared softmax denominator
cancels in the ratio of their attention weights, giving
\begin{equation}
\log\frac{a_{tj}}{a_{tk}}
=\frac{q_t^\top(k_j-k_k)}{\sqrt{d_h}} .
\label{eq:readrec-relative-attention}
\end{equation}

\begin{example}[Two readouts of the same history]
\label{ex:readrec-history}
Consider two history positions, one for guitar strings and one for a
USB audio interface, followed by two readouts. With unit RMS scales,
take their normalized inputs to be the basis vectors $e_1,\ldots,e_4$
in prefix order. Use a head of width two with identity positional
rotations. Its keys and values take the first two coordinates, and
its queries take the last two scaled by $\sqrt{2}\log 2$.

The first readout gives logit $\log 2$ to the strings, and the second
gives it to the interface. The other visible logits and both readout
values are zero. The first readout cannot see the fourth position.
Equation~\eqref{eq:readrec-attention} then gives both attention rows:
\begin{equation*}
\begin{aligned}
a_{3,\cdot}&=\tfrac14(2,1,1,0),
&c_3&=(1/2,1/4)^\top,\\
a_{4,\cdot}&=\tfrac15(1,2,1,1),
&c_4&=(1/5,2/5)^\top.
\end{aligned}
\end{equation*}
The strings receive twice the weight of the interface at the first
readout and half its weight at the second.

Keep the readout embeddings fixed and perturb the strings token so
its normalized input becomes $e_1+\delta e_2$. For sufficiently small
$\delta$, local invertibility ensures that this is attainable. The
first readout uses the first key coordinate to score the strings.
Their weight stays at $1/2$ and their value becomes $(1,\delta)^\top$,
giving
\begin{equation*}
c_3(\delta)=\big(1/2,\,1/4+\delta/2\big)^\top.
\end{equation*}
With $W_O=[e_1\ e_2]$, the first readout's attention residual shifts by
$(\delta/2)e_2$. The history changes its state even though its input
embedding and attention weights stay fixed.
\end{example}

From the second layer onward, later readouts can also attend to the
history-dependent states of earlier readouts.

\paragraph{\textbf{Predicting the title.}}
The start token follows all readouts and uses their states to predict
the first title token. For any position $s$ used for title prediction,
its attention output includes contributions from both the historical
tokens and the readouts.
\begin{equation}
\readrecterm{ReadRecHistory}{\sum_{j\in\mathcal H} a_{sj}v_j}{History tokens}
+
\readrecterm{ReadRecReadout}{\sum_{r=1}^{m}a_{s,T+r}v_{T+r}}{Readout states}.
\label{eq:readrec-title-context}
\end{equation}
From the second layer onward, the second sum uses readout values
computed from states that have already attended to the history.
A historical title token can thus influence the next-token score
through its own position and through the readouts that have gathered
its information. The two paths give title generation access to
individual title details and evidence combined across interactions.

\subsection{Training}
\label{sec:readrec-training}

We train on the prefix in Eq.~\eqref{eq:readrec-prefix} followed by
the target title. Under teacher forcing, each prediction conditions on
the prefix and the preceding target tokens. The resulting sequence
loss is the negative log-likelihood of the observed title:
\begin{equation}
\ell(H,y)=-\sum_{u=1}^{L}
\log \readrecterm{ReadRecPrediction}
{\pi_{\theta,P}(y_u\mid X(H;P),y_{<u})}{Target token probability}.
\label{eq:readrec-title-loss}
\end{equation}
Here $\pi_{\theta,P}$ is the vocabulary distribution from the language
model head. For a microbatch $\mathcal B$, we minimize
\begin{equation*}
\mathcal L_{\mathcal B} =
\frac{\sum_{(H,y)\in\mathcal B}\ell(H,y)}
{\sum_{(H,y)\in\mathcal B}|y|}.
\end{equation*}
The objective scores the title tokens and the end-of-prediction
token. It jointly updates the decoder parameters $\theta$ and
the readout embeddings $P$. A readout receives supervision through
its effect on the probabilities of those target tokens.

\begin{proposition}[Attention supervision]
\label{prop:readrec-gradient}
Let $g_t=\nabla_{c_t}\ell$ be the gradient from title prediction at a
readout head's output. The loss derivative with respect to the logit
at each visible position $j\in\mathcal J_t$ is
\begin{equation}
\frac{\partial\ell}{\partial\eta_{tj}}
=a_{tj}\,g_t^\top(v_j-c_t).
\label{eq:readrec-attention-gradient}
\end{equation}
\end{proposition}

\begin{proof}
Let $\delta_{kj}$ be one when $k=j$ and zero otherwise. Differentiating
the probabilities and their value mixture gives
\begin{equation*}
\begin{aligned}
\frac{\partial a_{tk}}{\partial\eta_{tj}}
&=a_{tk}(\delta_{kj}-a_{tj}),\\
\frac{\partial c_t}{\partial\eta_{tj}}
&=\sum_{k\in\mathcal J_t}
v_k a_{tk}(\delta_{kj}-a_{tj})\\
&=a_{tj}(v_j-c_t).
\end{aligned}
\end{equation*}
Taking the inner product with $g_t$ gives
Eq.~\eqref{eq:readrec-attention-gradient}.
\end{proof}

For target position $u$, let $f_u$ be the logits, $\pi_u$ their
softmax, and $e_{y_u}$ the one-hot vector for the target token.
The title loss sends the following gradient to the readout head:
\begin{equation}
g_t=\sum_{u=1}^{L}(\mathrm D_{c_t}f_u)^\top
(\pi_u-e_{y_u}).
\label{eq:readrec-title-gradient}
\end{equation}
The difference $v_j-c_t$ measures how increasing attention to
position $j$ shifts the current mixture. The inner product with
$g_t$ measures whether that shift helps predict the target title.
For example, if $g_t^\top(v_j-c_t)<0$, increasing the logit at $j$
locally lowers the title loss with the other logits fixed. For a
first-layer readout at $t=T+r$, the query contributes the gradient term
\begin{equation}
(\mathrm D_{p_r}q_t)^\top
\sum_{j\in\mathcal J_t}
\frac{a_{tj}\,g_t^\top(v_j-c_t)}{\sqrt{d_h}}\,k_j
\label{eq:readrec-query-gradient}
\end{equation}
to $\nabla_{p_r}\ell$. The factors in the sum depend on the history
keys and values and on the target title. Across training examples,
the query path updates the same embedding from these different
contexts. That embedding then gives the decoder a learned query
with which to read each new history. The residual, key, and value
paths also contribute to the embedding gradient.

\subsection{Inference}
\label{sec:readrec-inference}

The initial decoder pass encodes the prefix in
Eq.~\eqref{eq:readrec-prefix} and predicts the first title token.
Causal attention keeps the prefix states fixed across continuations,
as each layer computes them from earlier-layer prefix states.
The decoder reuses their cached keys and values as it scores the next
token of each candidate title.

The sequences $y(i)$ for $i\in\mathcal I$ define a prefix trie. At
each beam-search step, the current title prefix determines the valid
next tokens. A beam completes when it reaches the end-of-prediction
token along a valid title path. The decoder accumulates token
log-probabilities and applies the selected length penalty to rank
completed beams. Each beam for a user starts from the same history
and readout cache, and its later token predictions also condition
on the title prefix generated along that beam.

\section{Experiments}
\label{sec:experiments}
\begingroup
\setlength{\emergencystretch}{1.5em}
\newcommand{\experimentparagraph}[1]{\par\textbf{#1}\enspace\ignorespaces}

\subsection{Experimental Setup}

\experimentparagraph{Datasets.}
We evaluate next-item recommendation on three Amazon review
domains~\citep{ni2019amazon}.
Toys contains toys and games, Arts covers arts, crafts, and sewing supplies,
and Instruments covers musical instruments and accessories. We follow the
title-based preparation procedure of IntuRec~\citep{liu2026inturec}:
filter unavailable titles, apply iterative five-core filtering, and retain
a recent interaction window with at least 5,000 catalog items. Interactions
are divided chronologically into training, validation, and test sets with
an 80/10/10 ratio. Each example uses up to ten preceding interactions of
the same user, in their original order, to predict the next title. Histories
contain only interactions observed before the target. The catalog is fixed
across the splits; item IDs, ratings, and review text are not inputs to
the title decoder. Table~\ref{tab:dataset_stats} summarizes the data.

\begin{table}[t]
  \centering
  \caption{Dataset sizes and mean test history lengths.}
  \label{tab:dataset_stats}
  \small
  \begin{tabular}{@{}lrrr@{}}
    \toprule
    Statistic & Toys & Arts & Instruments \\
    \midrule
    Users               & 11,311 & 12,873 & 12,661 \\
    Catalog items       &  6,299 &  6,435 &  5,253 \\
    Training examples   & 53,898 & 70,117 & 70,168 \\
    Validation examples &  6,737 &  8,765 &  8,771 \\
    Test examples       &  6,738 &  8,765 &  8,771 \\
    Mean history length &   5.10 &   5.67 &   5.73 \\
    \bottomrule
  \end{tabular}
\end{table}

\begin{table*}[t]
\centering
\caption{Recommendation quality across three domains under matched decoding.}
\label{tab:local_results}
\scriptsize
\setlength{\tabcolsep}{2.7pt}
\renewcommand{\arraystretch}{1.12}
\resizebox{\textwidth}{!}{%
\begin{tabular}{ll*{10}{c}>{\columncolor{gray!12}}c*{3}{c}>{\columncolor{gray!12}}c}
\toprule
\multirow{2}{*}{Dataset} & \multirow{2}{*}{Metric} & \multicolumn{4}{c}{Traditional Methods} & \multicolumn{11}{c}{LLM-based Methods} \\
\cmidrule(lr){3-6}\cmidrule(lr){7-17}
 & & Caser & GRU4Rec & SASRec & ReaRec & LLM-Base & LLM-CoT & AlphaRec-BERT & BIGRec & LatentR$^{3}$-B & IntuRec-B & \textbf{ReadRec-B} & D$^{3}$ & LatentR$^{3}$-D & IntuRec-D & \textbf{ReadRec-D} \\
\midrule
\multirow{4}{*}{Toys} & Recall@5 & 0.0286 & 0.0251 & 0.0576 & 0.0702 & 0.0282 & 0.0324 & 0.0508 & 0.0788 & 0.0773 & \underline{0.0839} & \textbf{0.0862} & 0.0905 & 0.0896 & \underline{0.0913} & \textbf{0.0947} \\
 & Recall@10 & 0.0393 & 0.0381 & 0.0855 & 0.0908 & 0.0475 & 0.0536 & 0.0841 & 0.1057 & 0.1036 & \underline{0.1077} & \textbf{0.1088} & 0.1143 & 0.1122 & \underline{0.1162} & \textbf{0.1181} \\
 & NDCG@5 & 0.0203 & 0.0178 & 0.0341 & 0.0468 & 0.0176 & 0.0203 & 0.0308 & 0.0589 & 0.0568 & \underline{0.0633} & \textbf{0.0647} & 0.0686 & 0.0680 & \underline{0.0693} & \textbf{0.0714} \\
 & NDCG@10 & 0.0237 & 0.0220 & 0.0431 & 0.0534 & 0.0239 & 0.0271 & 0.0415 & 0.0675 & 0.0652 & \underline{0.0710} & \textbf{0.0720} & 0.0763 & 0.0753 & \underline{0.0773} & \textbf{0.0791} \\
\midrule
\multirow{4}{*}{Arts} & Recall@5 & 0.0776 & 0.0689 & 0.1017 & 0.1102 & 0.0585 & 0.0621 & 0.0815 & 0.1140 & 0.1114 & \textbf{0.1171} & \underline{0.1159} & \underline{0.1210} & 0.1183 & \underline{0.1210} & \textbf{0.1250} \\
 & Recall@10 & 0.0970 & 0.0851 & 0.1222 & 0.1312 & 0.0786 & 0.0844 & 0.1129 & \underline{0.1393} & 0.1360 & \underline{0.1393} & \textbf{0.1434} & \underline{0.1420} & 0.1395 & 0.1417 & \textbf{0.1450} \\
 & NDCG@5 & 0.0599 & 0.0526 & 0.0691 & 0.0896 & 0.0341 & 0.0366 & 0.0499 & 0.0986 & 0.0969 & \underline{0.0994} & \textbf{0.1000} & \underline{0.1036} & 0.1012 & 0.1026 & \textbf{0.1061} \\
 & NDCG@10 & 0.0661 & 0.0579 & 0.0757 & 0.0964 & 0.0407 & 0.0439 & 0.0600 & \underline{0.1066} & 0.1048 & \underline{0.1066} & \textbf{0.1089} & \underline{0.1103} & 0.1080 & 0.1093 & \textbf{0.1126} \\
\midrule
\multirow{4}{*}{Instruments} & Recall@5 & 0.0779 & 0.0738 & 0.0822 & 0.0969 & 0.0122 & 0.0236 & 0.0624 & \underline{0.1047} & 0.1027 & 0.1040 & \textbf{0.1051} & \underline{0.1059} & 0.1048 & 0.1047 & \textbf{0.1072} \\
 & Recall@10 & 0.0962 & 0.0916 & 0.0993 & 0.1180 & 0.0228 & 0.0405 & 0.0848 & \underline{0.1229} & 0.1221 & 0.1219 & \textbf{0.1250} & \underline{0.1253} & 0.1238 & 0.1230 & \textbf{0.1268} \\
 & NDCG@5 & 0.0653 & 0.0568 & 0.0485 & 0.0804 & 0.0071 & 0.0128 & 0.0341 & \underline{0.0904} & 0.0887 & 0.0896 & \textbf{0.0906} & \underline{0.0917} & 0.0909 & 0.0907 & \textbf{0.0924} \\
 & NDCG@10 & 0.0712 & 0.0625 & 0.0540 & 0.0871 & 0.0105 & 0.0184 & 0.0414 & \underline{0.0963} & 0.0950 & 0.0955 & \textbf{0.0970} & \underline{0.0980} & 0.0970 & 0.0967 & \textbf{0.0987} \\
\bottomrule
\end{tabular}%
}
\end{table*}

\begin{table*}[t]
\centering
\caption{Effect of the number of independent tail readouts. R and N denote Recall and NDCG.}
\label{tab:ablation-count}
\small
\setlength{\tabcolsep}{3.5pt}
\begin{tabular}{@{}l*{12}{r}@{}}
\toprule
Readouts & \multicolumn{4}{c}{Toys} & \multicolumn{4}{c}{Arts} & \multicolumn{4}{c}{Instruments} \\
\cmidrule(lr){2-5}\cmidrule(lr){6-9}\cmidrule(l){10-13}
 & R@5 & N@5 & R@10 & N@10 & R@5 & N@5 & R@10 & N@10 & R@5 & N@5 & R@10 & N@10 \\
\midrule
0 & 0.0914 & 0.0694 & 0.1158 & 0.0773 & 0.1210 & 0.1036 & 0.1420 & 0.1103 & 0.1059 & 0.0917 & 0.1253 & 0.0980 \\
1 & 0.0922 & 0.0694 & 0.1153 & 0.0770 & 0.1230 & 0.1050 & 0.1427 & 0.1114 & 0.1048 & 0.0905 & 0.1250 & 0.0970 \\
2 & 0.0938 & 0.0708 & 0.1158 & 0.0778 & 0.1210 & 0.1038 & 0.1415 & 0.1104 & 0.1057 & 0.0909 & 0.1250 & 0.0971 \\
\rowcolor{gray!12}
\textbf{4} & \textbf{0.0947} & \textbf{0.0714} & 0.1181 & \textbf{0.0791} & \textbf{0.1250} & \textbf{0.1061} & 0.1450 & \textbf{0.1126} & \textbf{0.1072} & \textbf{0.0924} & \textbf{0.1268} & \textbf{0.0987} \\
8 & 0.0932 & 0.0698 & \textbf{0.1198} & 0.0784 & 0.1200 & 0.1014 & \textbf{0.1452} & 0.1095 & 0.1063 & 0.0917 & 0.1267 & 0.0983 \\
16 & 0.0935 & 0.0703 & 0.1147 & 0.0772 & 0.1207 & 0.1028 & 0.1430 & 0.1099 & 0.1040 & 0.0904 & 0.1253 & 0.0973 \\
\bottomrule
\end{tabular}
\end{table*}

\begin{table*}[t]
\centering
\caption{Effect of readout placement, parameter sharing, and learnable inputs.}
\label{tab:ablation-structure}
\footnotesize
\setlength{\tabcolsep}{2.8pt}
\renewcommand{\arraystretch}{1.12}
\begin{tabular}{@{}llc*{12}{r}@{}}
\toprule
\multicolumn{3}{c}{Readout configuration} & \multicolumn{4}{c}{Toys} & \multicolumn{4}{c}{Arts} & \multicolumn{4}{c}{Instruments} \\
\cmidrule(lr){1-3}\cmidrule(lr){4-7}\cmidrule(lr){8-11}\cmidrule(l){12-15}
Placement & Embeddings & Learned & R@5 & N@5 & R@10 & N@10 & R@5 & N@5 & R@10 & N@10 & R@5 & N@5 & R@10 & N@10 \\
\midrule
\multicolumn{15}{@{}l}{\textbf{(a) Placement}} \\
\rowcolor{gray!12}
\textbf{Tail} & Independent & \readreccheck & \textbf{0.0947} & 0.0714 & 0.1181 & 0.0791 & \textbf{0.1250} & \textbf{0.1061} & \textbf{0.1450} & \textbf{0.1126} & \textbf{0.1072} & \textbf{0.0924} & \textbf{0.1268} & \textbf{0.0987} \\
None & -- & -- & 0.0914 & 0.0694 & 0.1158 & 0.0773 & 0.1210 & 0.1036 & 0.1420 & 0.1103 & 0.1059 & 0.0917 & 0.1253 & 0.0980 \\
Front & Independent & \readreccheck & 0.0939 & \textbf{0.0715} & 0.1172 & \textbf{0.0792} & 0.1213 & 0.1037 & 0.1420 & 0.1105 & 0.1056 & 0.0915 & 0.1244 & 0.0976 \\
Middle & Independent & \readreccheck & 0.0939 & 0.0700 & \textbf{0.1195} & 0.0783 & 0.1231 & 0.1038 & 0.1442 & 0.1106 & 0.1057 & 0.0913 & 0.1238 & 0.0971 \\
Interleaved & Independent & \readreccheck & 0.0922 & 0.0700 & 0.1164 & 0.0779 & 0.1214 & 0.1040 & 0.1423 & 0.1108 & 0.1042 & 0.0902 & 0.1226 & 0.0960 \\
Split tail & Independent & \readreccheck & 0.0907 & 0.0702 & 0.1134 & 0.0776 & 0.1215 & 0.1030 & 0.1440 & 0.1101 & 0.1052 & 0.0912 & 0.1262 & 0.0980 \\
\midrule
\multicolumn{15}{@{}l}{\textbf{(b) Parameter sharing}} \\
\rowcolor{gray!12}
\textbf{Tail} & Independent & \readreccheck & \textbf{0.0947} & \textbf{0.0714} & \textbf{0.1181} & \textbf{0.0791} & \textbf{0.1250} & \textbf{0.1061} & \textbf{0.1450} & \textbf{0.1126} & \textbf{0.1072} & \textbf{0.0924} & \textbf{0.1268} & \textbf{0.0987} \\
Tail & Shared & \readreccheck & 0.0925 & 0.0705 & 0.1159 & 0.0781 & 0.1207 & 0.1033 & 0.1428 & 0.1105 & 0.1045 & 0.0907 & 0.1250 & 0.0973 \\
Interleaved & Independent & \readreccheck & 0.0922 & 0.0700 & 0.1164 & 0.0779 & 0.1214 & 0.1040 & 0.1423 & 0.1108 & 0.1042 & 0.0902 & 0.1226 & 0.0960 \\
Interleaved & Shared & \readreccheck & 0.0919 & 0.0696 & 0.1174 & 0.0779 & 0.1215 & 0.1039 & 0.1432 & 0.1109 & 0.1040 & 0.0906 & 0.1229 & 0.0967 \\
\midrule
\multicolumn{15}{@{}l}{\textbf{(c) Learnable inputs}} \\
\rowcolor{gray!12}
\textbf{Tail} & Independent & \readreccheck & \textbf{0.0947} & \textbf{0.0714} & 0.1181 & 0.0791 & \textbf{0.1250} & \textbf{0.1061} & \textbf{0.1450} & \textbf{0.1126} & \textbf{0.1072} & \textbf{0.0924} & \textbf{0.1268} & \textbf{0.0987} \\
Tail & Independent & \(\times\) & 0.0931 & 0.0709 & \textbf{0.1190} & \textbf{0.0793} & 0.1232 & 0.1045 & 0.1428 & 0.1108 & 0.1056 & 0.0918 & 0.1244 & 0.0978 \\
\bottomrule
\end{tabular}
\end{table*}

\begin{figure*}[t]
  \centering
  \includegraphics[width=.75\textwidth]{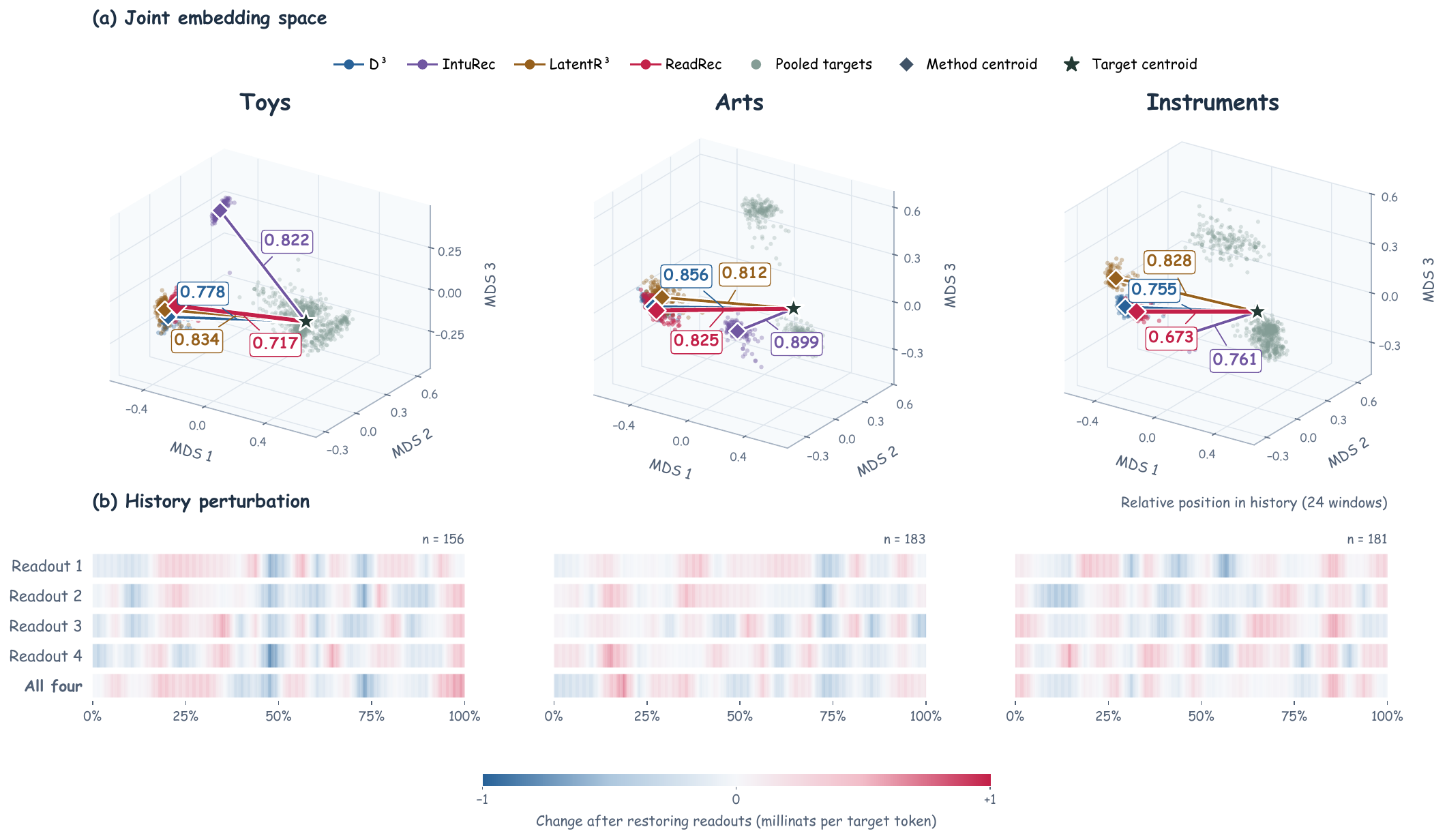}
  \caption{Projected readout states and score changes after restoring them.}
  \Description{Three columns show Toys, Arts, and Instruments. Each top
  panel shows four methods' projected states and their centroid distances
  to pooled targets. Each bottom panel shows five horizontal strips of
  restoration scores over 24 relative history positions.}
  \label{fig:embedding-history}
\end{figure*}
\begin{table*}[t]
\centering
\caption{Effect of attention paths and fine-tuning on recommendation quality.}
\label{tab:ablation-paths-finetuning}
\label{tab:ablation-paths}
\label{tab:finetuning}
\footnotesize
\setlength{\tabcolsep}{3pt}
\renewcommand{\arraystretch}{1.15}
\begin{tabular}{@{}ccc*{12}{r}@{}}
\toprule
\multicolumn{3}{c}{Model configuration} & \multicolumn{4}{c}{Toys} & \multicolumn{4}{c}{Arts} & \multicolumn{4}{c}{Instruments} \\
\cmidrule(lr){1-3}\cmidrule(lr){4-7}\cmidrule(lr){8-11}\cmidrule(l){12-15}
\shortstack{Input $\to$\\Readouts} & \shortstack{Readouts $\to$\\Title} & Tuning & R@5 & N@5 & R@10 & N@10 & R@5 & N@5 & R@10 & N@10 & R@5 & N@5 & R@10 & N@10 \\
\midrule
\multicolumn{15}{@{}l}{\textbf{(a) Information paths}} \\
\rowcolor{gray!12}
\readreccheck & \readreccheck & \textbf{Full} & \textbf{0.0947} & \textbf{0.0714} & \textbf{0.1181} & \textbf{0.0791} & \textbf{0.1250} & \textbf{0.1061} & 0.1450 & \textbf{0.1126} & \textbf{0.1072} & \textbf{0.0924} & 0.1268 & \textbf{0.0987} \\
\(\times\) & \readreccheck & Full & 0.0923 & 0.0704 & 0.1150 & 0.0778 & 0.1213 & 0.1040 & 0.1410 & 0.1103 & 0.1066 & 0.0915 & \textbf{0.1280} & 0.0984 \\
\readreccheck & \(\times\) & Full & 0.0929 & 0.0708 & 0.1146 & 0.0778 & 0.1240 & 0.1048 & \textbf{0.1454} & 0.1117 & 0.1060 & 0.0910 & 0.1265 & 0.0980 \\
\midrule
\multicolumn{15}{@{}l}{\textbf{(b) Fine-tuning strategy}} \\
\rowcolor{gray!12}
\readreccheck & \readreccheck & \textbf{Full} & \textbf{0.0947} & \textbf{0.0714} & \textbf{0.1181} & \textbf{0.0791} & \textbf{0.1250} & \textbf{0.1061} & \textbf{0.1450} & \textbf{0.1126} & \textbf{0.1072} & \textbf{0.0924} & \textbf{0.1268} & \textbf{0.0987} \\
\readreccheck & \readreccheck & LoRA & 0.0833 & 0.0619 & 0.1067 & 0.0696 & 0.1132 & 0.0978 & 0.1345 & 0.1046 & 0.1009 & 0.0873 & 0.1160 & 0.0922 \\
\bottomrule
\end{tabular}
\end{table*}

\begin{table*}[t]
\centering
\caption{Parameter counts, training cost, and online inference cost on one A800.}
\label{tab:efficiency}
\label{tab:parameters}
\label{tab:cost}
\small
\setlength{\tabcolsep}{3.4pt}
\renewcommand{\arraystretch}{1.14}
\begin{tabular}{@{}lrrrlrrrrr@{}}
\toprule
\multirow{2}{*}{Model} & \multicolumn{3}{c}{Parameters (M)} & \multirow{2}{*}{Domain} & \multicolumn{2}{c}{Training} & \multicolumn{3}{c}{Inference} \\
\cmidrule(lr){2-4}\cmidrule(lr){6-7}\cmidrule(l){8-10}
 & Final & Trainable & Pipeline & & s/update & GiB & ms/user & GiB & Tokens/title \\
\midrule
 & & & & Toys & 5.35 & 14.41 & 171.09 & \textbf{4.77} & 15.91 \\
 & & & & Arts & 5.29 & 14.66 & 203.19 & \textbf{5.49} & 21.98 \\
\multirow{-3}{*}{BIGRec} & \multirow{-3}{*}{1,543.30} & \multirow{-3}{*}{1,543.30} & \multirow{-3}{*}{1,543.30} & Instruments & 5.33 & 14.42 & \textbf{195.22} & \textbf{5.26} & 20.73 \\
\midrule
 & & & & Toys & 9.79 & 17.05 & 426.68 & 8.62 & 14.89 \\
 & & & & Arts & 9.62 & 18.13 & 529.20 & 9.70 & 21.66 \\
\multirow{-3}{*}{IntuRec} & \multirow{-3}{*}{1,557.47} & \multirow{-3}{*}{1,557.47} & \multirow{-3}{*}{3,100.77} & Instruments & 9.69 & 17.76 & 519.48 & 9.34 & 20.32 \\
\midrule
\rowcolor{gray!12}
 & & & & Toys & \textbf{5.30} & 14.39 & \textbf{159.18} & 4.86 & 15.00 \\
\rowcolor{gray!12}
 & & & & Arts & \textbf{5.28} & 14.74 & \textbf{199.42} & 5.61 & 21.65 \\
\rowcolor{gray!12}
\multirow{-3}{*}{\textbf{ReadRec}} & \multirow{-3}{*}{1,543.31} & \multirow{-3}{*}{1,543.31} & \multirow{-3}{*}{1,543.31} & Instruments & \textbf{5.30} & 14.42 & 195.88 & 5.36 & 20.62 \\
\midrule
 & & & & Toys & 8.23 & \textbf{5.50} & 259.60 & 6.01 & 15.03 \\
 & & & & Arts & 8.23 & \textbf{7.09} & 328.44 & 7.16 & 21.87 \\
\multirow{-3}{*}{ReadRec-LoRA} & \multirow{-3}{*}{1,561.78} & \multirow{-3}{*}{18.48} & \multirow{-3}{*}{1,561.78} & Instruments & 8.21 & \textbf{6.51} & 330.65 & 6.78 & 20.42 \\
\bottomrule
\end{tabular}
\end{table*}

\experimentparagraph{Metrics.}
We report Recall and NDCG at 5 and 10 over the complete test splits
using the full catalog. We map ranked IDs to titles and apply the
same cleaned title matching to every method. A match at rank
$r\leq K$ contributes $1$ to Recall@$K$ and $1/\log_2(r+1)$ to
NDCG@$K$. Both scores are zero when the target is absent from the
top $K$. For duplicates, we use the final matching position.

\experimentparagraph{Baselines.}
Table~\ref{tab:local_results} includes Caser~\citep{tang2018caser},
GRU4Rec~\citep{hidasi2016gru4rec}, SASRec~\citep{kang2018sasrec}, and
ReaRec~\citep{tang2026rearec} as sequential recommenders;
LLM-Base and LLM-CoT~\citep{liu2026inturec} as prompted LLMs; and
AlphaRec-BERT~\citep{sheng2025alpharec}, BIGRec~\citep{bao2025bigrec},
D$^{3}$~\citep{bao2024d3}, and IntuRec~\citep{liu2026inturec} as trained
language-model-based comparisons.
LLM-Base and LLM-CoT use the pretrained backbone without task fine-tuning.
AlphaRec-BERT uses BERT item features in the AlphaRec
implementation.
The conventional models are adapted to these data splits and title-based
evaluation. ReadRec-B is compared with BIGRec and IntuRec-B, and ReadRec-D
with D$^{3}$ and IntuRec-D.
IntuRec uses 15 candidates, one latent step, and its candidate auxiliary
loss with weight one. Candidate balancing is calibrated on validation
data. The B and D results of each model reuse its trained weights and differ in
the corresponding decoding setting. The D comparisons use the decoding-only
D$^3$ variant provided in IntuRec's public implementation.

\experimentparagraph{Training and selection.}
We use Qwen2.5-1.5B~\citep{qwen2024report} as the backbone and place four
independent readouts after the history prompt. The same readout
configuration is used across all domains. Full-parameter fine-tuning uses
AdamW with a learning rate of $3\times10^{-4}$ and a batch size of 128.
Models are selected by validation loss. We use a beam width of ten
with catalog constraints and use D decoding throughout the structural
and fine-tuning comparisons.

\subsection{Overall Performance}

\experimentparagraph{Recommendation quality in the B group.}
ReadRec-B improves on BIGRec in all 12 domain--metric comparisons and
on IntuRec-B in 11 of 12 under the same B decoding setting
(Table~\ref{tab:local_results}). On Toys, it raises Recall@5 to 0.0862,
compared with 0.0788 for BIGRec and 0.0839 for IntuRec-B, and NDCG@5
to 0.0647, compared with 0.0589 and 0.0633. It leads both methods on
all four metrics in Instruments. The Arts results further show the
benefit across recommendation depth: ReadRec-B reaches Recall@10 of
0.1434 versus 0.1393 for both baselines and leads the B group on both
NDCG metrics. Together, these results show improvements in target
coverage and ranking quality through readouts formed in the same
decoder pass that processes the interaction history.

\experimentparagraph{Recommendation quality in the D group.}
ReadRec-D leads D$^{3}$ and IntuRec-D on all four metrics in all three
domains under the common D decoding setting. Its Recall@5 reaches
0.0947, 0.1250, and 0.1072 on Toys, Arts, and Instruments, respectively.
Relative to IntuRec-D, these correspond to improvements of
\textbf{3.7\%, 3.3\%, and 2.4\%}. The gains extend to Recall@10 and
both NDCG metrics, demonstrating that the readouts improve both retrieval
and discounted ranking quality. D$^{3}$ already strengthens the decoder
baseline through its scoring rule; the additional gains of ReadRec-D
show that history readouts complement this decoding choice.

\subsection{Readout Design}
\label{sec:readout-design}

\experimentparagraph{Number of readouts.}
We compare $m\in\{0,1,2,4,8,16\}$ independent tail readouts under the
same training procedure (Table~\ref{tab:ablation-count}). Four readouts
achieve the highest Recall@5, NDCG@5, and NDCG@10 in all three domains,
leading ten of the twelve metric columns. Against the no-readout control,
Recall@5 improves from 0.0914 to 0.0947 on Toys, from 0.1210 to 0.1250
on Arts, and from 0.1059 to 0.1072 on Instruments. Eight readouts yield
slightly higher Recall@10 on Toys and Arts. On Arts, their 0.0002
gain in Recall@10 comes with a 0.0050 drop in Recall@5 relative to
four readouts. Increasing $m$ puts more positions between the
history and the first prediction token. Four readouts give the
strongest top-five results with a short extension to the prefix.

\experimentparagraph{Placement.}
Tail placement gives each readout access to the full history and to
earlier readouts under causal attention. Among the five layouts in
Table~\ref{tab:ablation-structure}(a), it gives the highest Recall@5
in every domain and leads all four metrics on Arts and Instruments.
With front placement, the readouts precede the titles, so the
causal mask prevents them from incorporating those titles into
their own states. An interleaved readout sees the titles that precede
it. On Arts, moving the four interleaved readouts to the tail raises
Recall@5 from 0.1214 to 0.1250. On Instruments it raises Recall@5 from
0.1042 to 0.1072. This placement contrast motivates testing the
history-to-readout path directly while holding the positions fixed.

\experimentparagraph{Parameter sharing.}
Table~\ref{tab:ablation-structure}(b) keeps four positions and compares
independent input embeddings with one shared embedding. Independent
tail inputs lead all twelve metrics, with Recall@5 of 0.0947, 0.1250,
and 0.1072 versus 0.0925, 0.1207, and 0.1045 for shared tail inputs.
In the tail layout the readouts see the same historical titles,
and separate inputs let them weight that common evidence differently.
With interleaved readouts, the visible part of the history already
varies by position. In that layout, the effect of sharing the
initial embedding depends on which ranking metric we measure.

\experimentparagraph{Learnable inputs.}
Keeping the decoder trainable in both conditions isolates the effect
of learning the readout inputs (Table~\ref{tab:ablation-structure}(c)).
Learning them improves Recall@5 and NDCG@5 in all three domains,
with Recall@5 of 0.0947, 0.1250, and 0.1072 versus 0.0931, 0.1232,
and 0.1056 for readouts held fixed at their initialization.
The fixed-input model can still contextualize the four positions.
The comparison therefore measures the benefit of adapting their
starting embeddings in addition to the decoder parameters, with
the same readout positions available to both models.

\subsection{Information Paths}
\label{sec:information-paths}

\experimentparagraph{History access through readouts.}
Table~\ref{tab:ablation-paths}(a) blocks either readout attention to
the text prefix or prediction attention to the readouts. A check mark
denotes an open path. The restrictions apply in all layers at training
and test time. Every variant keeps four readouts and lets the title
decoder attend directly to the historical item tokens when it
predicts the next title from the catalog.
Closing the upstream path leaves four positions visible to the
prediction tokens but prevents those positions from attending to
the input prefix. Closing the downstream path lets the readouts
build history-dependent states but removes them from the positions
the title tokens can attend to. Both controls keep the causal
sequence and the direct history-to-title path intact.

\experimentparagraph{Contribution to top-ranked relevance.}
Keeping both connections open gives the highest Recall@5 and NDCG@5
in every domain. On Arts, the full route achieves Recall@5 of 0.1250,
compared with 0.1213 when input-to-readout attention is closed and
0.1240 when readout-to-title attention is closed.
For example, on Arts, closing the readout-to-title path shifts
Recall@10 from 0.1450 to 0.1454 and NDCG@10 from 0.1126 to 0.1117.
That contrast shows why both metrics matter. The open path gives
more weight to higher-ranked targets, even when coverage over the
top ten is similar. Together with the placement controls, these
results connect the early-rank gains to both what the readouts see
and whether the title decoder can use their states.

\subsection{Fine-Tuning Strategy}
\label{sec:finetuning}

\experimentparagraph{Joint adaptation for ranking quality.}
Table~\ref{tab:finetuning}(b) compares full-parameter adaptation with
LoRA~\citep{hu2022lora} under the same data, learning rate, effective
batch, and maximum training budget. LoRA uses rank 16 and scaling 32 on
all seven attention and feed-forward projections, with trainable readout
inputs and special-token rows. Full-parameter tuning leads all twelve
metrics. Relative to LoRA, Recall@5 improves by approximately
\textbf{13.7\%, 10.4\%, and 6.2\%} on Toys, Arts, and Instruments,
respectively. Joint adaptation lets the decoder learn how to read the
history into the intermediate states and how to use them for ranking.

\experimentparagraph{Low-rank adaptation for training memory.}
LoRA trains 18.48 million parameters, a 98.8\% reduction relative to
full-parameter ReadRec, while retaining the four-readout architecture
and single-stage generation. Its training memory is 5.50--7.09 GiB,
compared with 14.39--14.74 GiB for full-parameter ReadRec, a reduction
of 51.9--61.8\% under the same training budget (Table~\ref{tab:cost}).
Both tuning strategies operate on the same input sequence. The
choice changes which parameters adapt during training while the
decoder uses the same four readout positions at inference.

\subsection{Computational Cost}
\label{sec:cost}

\experimentparagraph{Measurement protocol.}
We profile each model on one A800 80GB with a common backend. Inference
uses 128 fixed validation histories per domain, batches of eight,
ten final beams, and D scoring with full-catalog constraints. IntuRec
keeps both models resident and generates and tokenizes 15 candidates
online. Training times cover forward, backward, and AdamW for
128 examples per update. Timings are medians of three warm runs and
exclude loading, data preparation, first-stage training, and candidate
precomputation. Memory is peak PyTorch allocation. LoRA uses unmerged
FP32 adapters on the BF16 backbone.

\experimentparagraph{Parameters and training cost.}
Four readouts add \textbf{6,144 parameters}. ReadRec takes 5.28--5.30
seconds per update across the three domains, close to BIGRec's
5.29--5.35 seconds. Compared with IntuRec's 9.62--9.79 seconds per
final-stage update, that is a 45--46\% reduction in measured training
time per update (Table~\ref{tab:parameters}).

\experimentparagraph{Single-stage serving.}
ReadRec achieves \textbf{2.65--2.68 times IntuRec's online throughput}
by forming readouts in the history pass and reusing their cached states
throughout title generation. The single decoder also reduces serving
parameters by \textbf{50.2\%}, from 3,100.77 to 1,543.31 million,
and lowers peak inference memory by 42--44\% across the three domains.
The final titles have similar lengths under the matched decoding
setting. On Arts, for example, IntuRec and ReadRec average 21.66
and 21.65 tokens per title, respectively, while their online times
are 529.20 and 199.42\,ms per user. The time difference is consistent
with the work involved in the extra candidate generation pass.
ReadRec pays for the additional readout positions during prefilling
and reuses their cached keys and values for all subsequent title tokens.

\begin{figure*}[t]
  \centering
  \includegraphics[width=.75\textwidth]{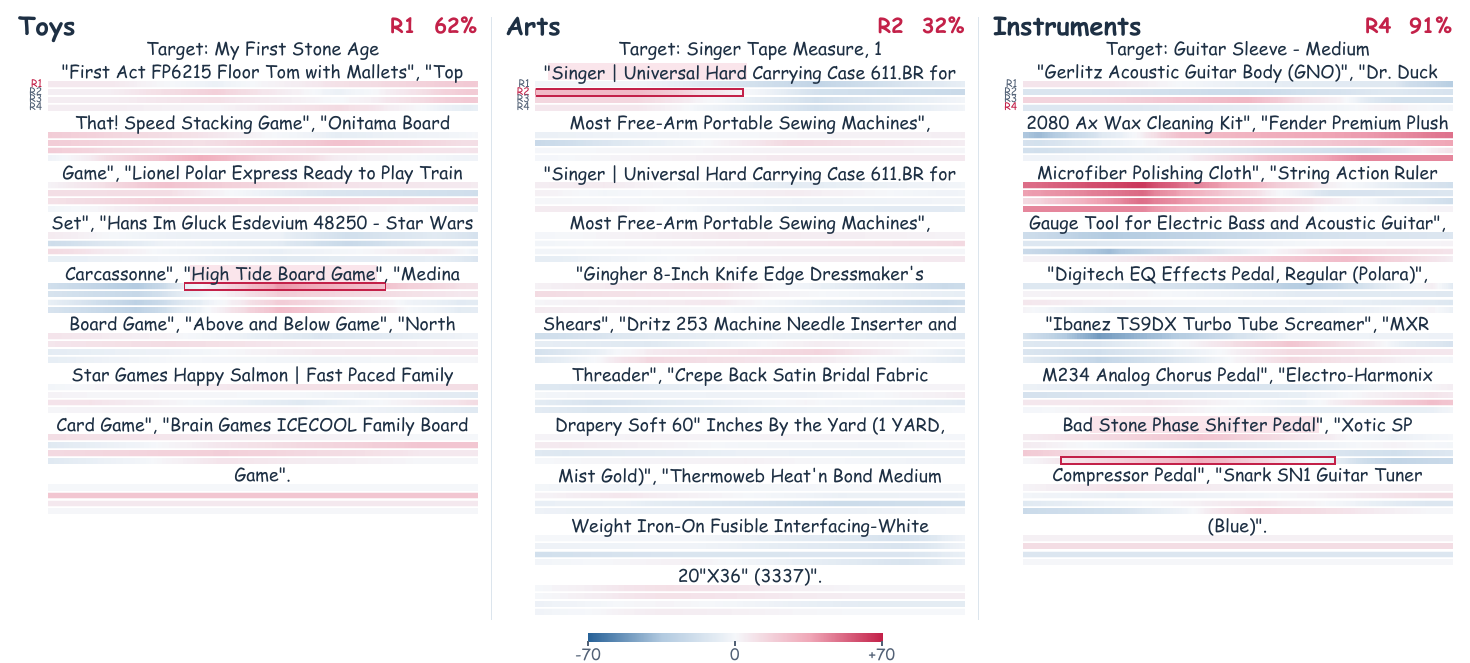}
  \caption{Target-score recovery from individual readouts in three selected cases.}
  \Description{Three side-by-side cases pair their full interaction
  histories with four heat bands. Restoring readouts one, two, and four
  recovers 62, 32, and 91 percent of the score drop for the highlighted
  spans in Toys, Arts, and Instruments, respectively.}
  \label{fig:readout-cases}
\end{figure*}

\subsection{What Do the Readouts Carry?}
\label{sec:readout-analysis}

\experimentparagraph{Geometry of contextual states.}
We use classical MDS with cosine dissimilarities to project the final
states of D$^3$'s start token, IntuRec's and LatentR$^3$'s latent
positions, and ReadRec's last readout. Each model encodes the true
next titles for 192 matched validation histories per domain.
Figure~\ref{fig:embedding-history}(a) shows the Euclidean distances
to the pooled target centroid. ReadRec is closer than D$^3$ and
IntuRec in all domains and has the shortest distance on Toys
(0.717) and Instruments (0.673). On Arts, LatentR$^3$ and ReadRec
give the two closest centroids, at 0.812 and 0.825, respectively.

Paired cosine distances show the same ordering in the
original spaces. For ReadRec and LatentR$^3$, the means are
0.774 versus 0.838 on Toys and 0.978 versus 0.904 on Arts.
The Instruments comparison is 0.779 versus 0.850.

\experimentparagraph{Tracing evidence through a readout.}
We partition each history into 24 equal relative windows, rounded to
token boundaries, and block attention to one window in every decoder
block. With the mask in place, we replace the residual state of a
readout at the input to block 15 with the state from the intact history.
We score the true title token by token, conditioning on its true prefix,
and subtract the mean log probability under masking alone.
Figure~\ref{fig:embedding-history}(b) aggregates 156 Toys, 183 Arts,
and 181 Instruments histories with at least 24 history tokens.
The bands show signed mean changes in millinats per target token
for each readout and for restoring all four together. Averaged over
windows in the final quarter of the history, masking lowers the
target score by 29.7 on Toys, 22.0 on Arts, and 7.7 on Instruments.
This is the largest drop of the four quarters in every domain.
The final quarter also contains the most influential window in
44\% of the histories with a positive masking drop on Toys, 43\%
on Arts, and 40\% on Instruments. The average thus favors recent context,
while many users' title scores are most sensitive to an earlier
part of their history.

\experimentparagraph{The strongest readout depends on the history.}
The mean recovery for any one readout and relative window has
magnitude below 1 millinat per token. To examine variation across
histories, we take the window whose removal lowers each target score
the most. Of 519 histories where masking lowers the score for at
least one window, 439 recover some of that drop when we restore
at least one readout. Each of the four positions gives the largest
positive recovery for at least 100 histories. Thus the position
that carries the most recoverable evidence varies even though the
same learned embeddings initialize the readouts for every user.

Joint restoration can have a different effect from restoring an
individual state. In 152 of the 439 histories with a positive
individual recovery, restoring all four states lowers the score
relative to masking alone. The title decoder operates on the
combined readout states and the visible history, so each measured
recovery depends on which other states the decoder receives.
Figure~\ref{fig:readout-cases} connects these effects to three
specific histories and their next-item predictions.

\experimentparagraph{Toys.}
\emph{High Tide Board Game} appears amid several game titles, including
\emph{Onitama}, \emph{Medina}, and \emph{Above and Below}. It reinforces
the board-game preference that makes \emph{My First Stone Age} a
plausible next item. When the highlighted title is masked, the other
games remain visible, yet the target score falls by 63.5 millinats per
token. Restoring R1 recovers 39.1 (62\%), the largest recovery among the
four individual readouts for that span. R2, R3, and R4 recover
18.7, 18.9, and 26.2, respectively. The gains occur with the same
surrounding game titles visible. Several states can therefore
carry information useful for the same prediction, with R1 carrying
the strongest recoverable signal in this history.

\experimentparagraph{Arts.}
The highlighted text \emph{Singer | Universal Hard} starts the first
of two occurrences of a Singer sewing-machine carrying case. The
case, dressmaker's shears, and needle threader establish a sewing
context, and the target \emph{Singer Tape Measure, 1} shares the
brand while serving a different sewing task. The second occurrence
remains visible, so masking the first prefix removes one occurrence of
the brand and product cue. The target score drops by 87.1, and
restoring R2 recovers 27.5 (32\%). Restoring R3 recovers 14.0, about
half as much. Both restorations use the same visible history,
including the second brand mention. Their difference shows that the
score depends on which readout carries the restored context.

\experimentparagraph{Instruments.}
\emph{Stone Phase Shifter Pedal} belongs to an Electro-Harmonix effects
pedal. Other pedals, an instrument tuner, and a string-action ruler
place it within a broader guitar-equipment history. The target
\emph{Guitar Sleeve -- Medium} is a protective accessory, so its
connection to the masked pedal comes from the shared guitar context.
Masking the span costs 35.1 millinats per token. Restoring R4 recovers
31.8 (91\%) and R1 recovers 22.4, while R2 and R3 lower the masked
score by 10.9 and 5.0. Restoring all four together changes the masked
score by $-4.7$, despite the gains from R4 and R1 individually. This
nonadditivity shows that the gain from R4 depends on which other
readout states are available to the decoder when it scores the title.

Across the examples, restoring a readout can recover a cue about
category, brand, or use while the source tokens stay hidden. The
full-split ablations in Table~\ref{tab:ablation-paths} connect this
pathway to top-five ranking with direct access to the history.

\endgroup

\vspace{-.5\baselineskip}
\section{Conclusion}
\begingroup
\setlength{\emergencystretch}{1.5em}
ReadRec forms latent readouts in the same pass that encodes the
original item titles. The four starting embeddings add 6,144
parameters. With parts of the history masked, the readout that
recovers the most evidence varies across histories. Under matched
D decoding, ReadRec improves all four ranking metrics over
D$^3$ and IntuRec-D across three domains. It serves 2.65--2.68
times as many users per second as IntuRec while using
50.2\% fewer parameters in the online recommendation pipeline.
\par
\endgroup

\setlength{\parfillskip}{0pt plus 1fil}
\setlength{\parskip}{0pt}
\bibliographystyle{ACM-Reference-Format}
\bibliography{references}

\end{document}